\documentclass[a4paper,11pt]{article}
\pdfoutput=1 

\usepackage{jcappub_modified}

\usepackage[T1]{fontenc} 
\usepackage{graphicx}
\usepackage{epsfig}
\usepackage{rotate}
\usepackage{amsmath}
\usepackage{amssymb}
\usepackage{amsfonts}
\usepackage{bm}
\usepackage{tablefootnote}
\usepackage{enumerate}
\usepackage{afterpage}
\usepackage{xcolor}
\usepackage{natbib, hyperref}

\usepackage{multicol}
\usepackage{multirow}
\usepackage{booktabs} 

\usepackage{csquotes}
\usepackage{float}
\usepackage{comment}

\UseRawInputEncoding

\allowdisplaybreaks

\def\sa{\scriptscriptstyle{\rm A}}
\def\sb{\scriptscriptstyle{\rm B}}
\def\sc{\scriptscriptstyle{\rm C}}
\def\sq{\scriptscriptstyle{\rm Q}}
\def\sr{\scriptscriptstyle{\rm R}}
\def\sm{\scriptscriptstyle{\rm M}}

\def\be{\begin{equation}}
\def\ee{\end{equation}}
\def\bea{\begin{eqnarray}}
\def\eea{\end{eqnarray}}

\newcommand{\orcid}[1]{\href{https://orcid.org/#1}{\,\includegraphics[width=8px]{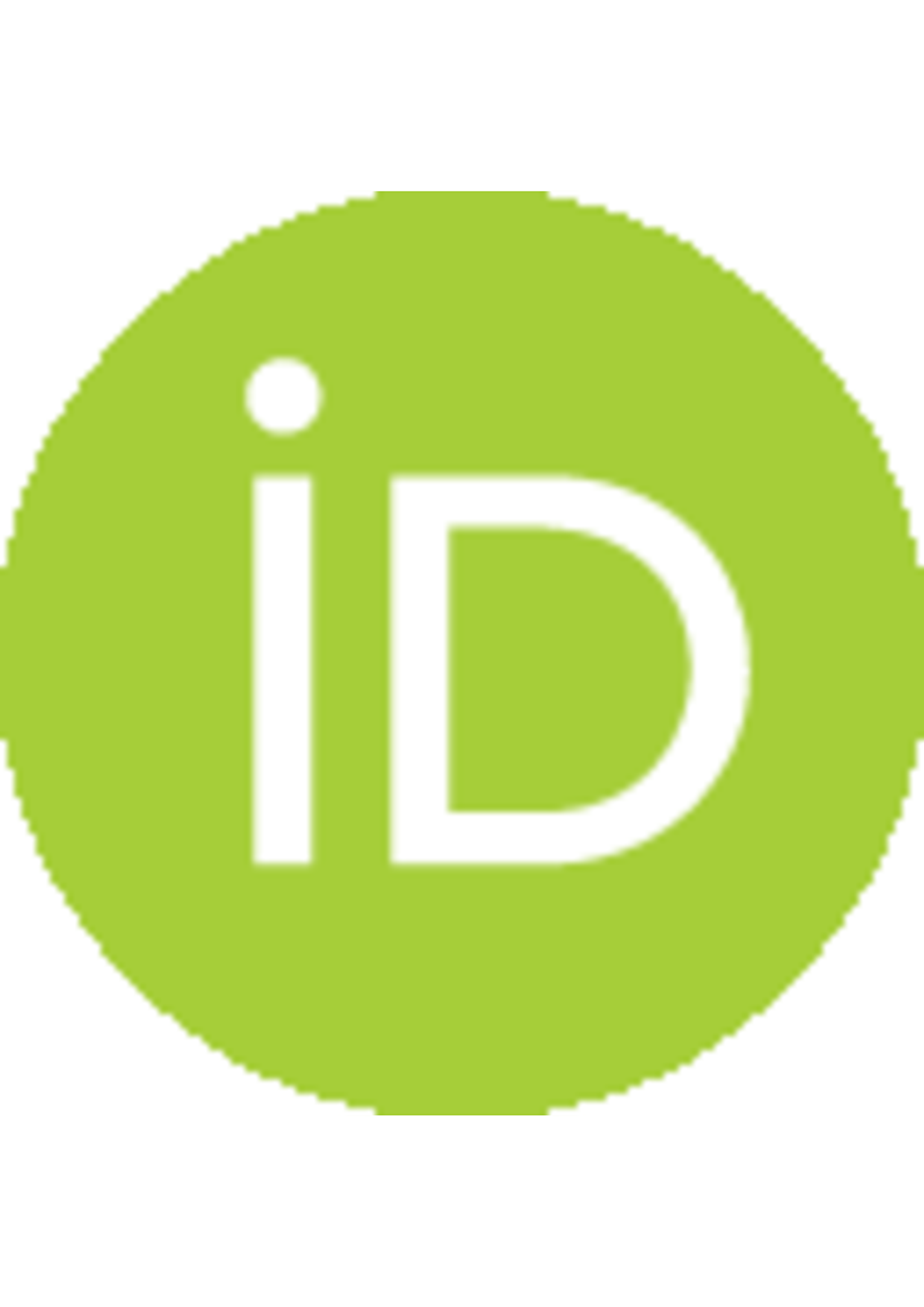}}}

\usepackage{pgf,tikz}
\usetikzlibrary{arrows}

\usepackage{soul}
\usepackage{xcolor}
\setstcolor{blue}
\usepackage{cancel}

\title{{A self-consistent interacting dark sector model}}

\author{
S\^ecloka L. Guedezounme$^{a}$\orcid{0009-0000-9200-8584},\footnote{Corresponding author.}
Bikash R. Dinda$^{a,b}$\orcid{0000-0001-5432-667X},\\
Roy Maartens$^{a,b}$\orcid{0000-0001-9050-5894}
}

\affiliation[a]{Department of Physics \& Astronomy, University of the Western Cape, Cape Town 7535, South Africa}

\affiliation[b]{National Institute for Theoretical \& Computational Science, Cape Town 7535, South Africa}

\emailAdd{seclokaguedezounme@gmail.com}
\emailAdd{bikashrdinda@gmail.com}
\emailAdd{rmaartens@uwc.ac.za}

\abstract{Observational tests of dark energy based on background cosmological models are important probes of the standard model and its parameters. However such tests, and the conclusions drawn from them, are incomplete until the perturbed cosmological model is specified and tested. Without this, it remains unclear whether there is any self-consistent model that produces a given background model.
This is particularly important in the case of dynamical dark energy models, including models defined only via an equation of state and models that interact with dark matter.
We investigate a covariant and self-consistent model for interacting quintessence dark energy and dust dark matter, in which the background model is derived from the perturbed model.
In order to ensure that dark matter obeys the Equivalence Principle, there is no momentum transfer in the dark matter rest frame. We constrain the model using CMB distance priors, DESI DR2 BAO, Pantheon+ and redshift-space distortion measurements from SDSS and DESI. The model provides a background fit that is comparable to $w_0w_a$CDM and has a better best-fit $\chi^2$ than $\Lambda$CDM. Although the inclusion of growth measurements  does not significantly improve the background parameter constraints, it does show consistency of the background and perturbed tests. 
The data prefer a transfer of energy from quintessence to dark matter at $\sim\!2\sigma$, consistent with a high matter density ($\Omega_{{\scriptscriptstyle{\rm M},}0} \approx 0.31$) and growth rate ($\sigma_{8,0}\approx 0.85$) at late times. 
}

\usepackage[toc]{appendix}

\begin{document}

\maketitle
\date{\today}


\section{Introduction}
\label{sec:intro}

Recent cosmological measurements from the Dark Energy Spectroscopic Instrument (DESI) Baryon Acoustic Oscillation (BAO) data, when combined with Cosmic Microwave Background (CMB) observations and Type Ia Supernovae (SN Ia) compilations, have revealed evidence for dynamical dark energy. When parametrised using the equation of state, $w(a) = w_0 + w_a(1-a)$, these datasets indicate an apparent crossing of the phantom divide ($w = -1$), shifting from $w < -1$ at intermediate redshifts ($z \sim 0.5-1$) to $w > -1$ at the present epoch \cite{DESI:2025zgx}.

In standard cosmological frameworks, several mechanisms have been proposed to explain or accommodate such phantom-like behaviour:
\begin{itemize}
    \item \emph{Phantom scalar fields and modified gravity:} Direct crossing can formally be realised by introducing kinetic terms with the ``wrong'' sign (phantom fields) or within extended scalar-tensor and Horndeski theories. However, canonical non-interacting scalar fields (such as quintessence) strictly obey the null energy condition, $w \ge -1$, while phantom field models are typically affected by severe theoretical pathologies, including quantum vacuum ghosts, and future singularities 
    (see e.g. \cite{Tsujikawa:2025wca})
    \item \emph{Apparent phantom crossing from dark sector interactions:} An alternative to invoking  phantom fields or modified gravity is provided by models  
    in which dark energy (DE) and cold dark matter (CDM) exchange energy and momentum (see e.g. \cite{Guedezounme:2025wav,Pompeu:2026zad,Yang:2026qmz,Gomez-Valent:2026ept,Babu:2026tfr,Sapone:2026smn} and references therein).
    In  interacting dark sector models, an energy transfer can modify the background expansion rate such that the reconstructed effective dark energy equation of state drops below $-1$, without any actual phantom behaviour.
\end{itemize} 

Beyond mimicking dynamical dark energy and accommodating the DESI BAO results, interacting dark sector  models can also alleviate cosmological tensions, including the Hubble constant ($H_0$) and large-scale structure ($\sigma_{8,0}$) discrepancies (see e.g. \cite{Gomez-Valent:2020mqn, Sabogal:2026bsw, Gao:2026egv, Richarte:2026cza} and references cited therein). Interacting dark sector models introduce distinctive signatures across cosmic history, impacting the  neutrino mass bounds, the sound horizon, and the growth rate of cosmic structures in both linear and nonlinear regimes \cite{Li:2026mbh, Saha:2026puc, Amendola:2003wa, Nunes:2026wfg, Figueruelo:2026tpw} and the lensing signal \cite{Caldera-Cabral:2009hoy}.

As pointed out in \cite{Amendola:1999er, Valiviita:2008iv, Pourtsidou:2013nha}, we need a covariant form for the dark sector energy-momentum transfer that holds in an inhomogeneous
universe, and reduces to the background form in a Friedman-Lema\^itre-Robertson-Walker (FLRW) universe. If we specify only the background form of the interaction, then the background dynamics with an energy transfer can be determined and the interaction parameters can be constrained by geometric observations. However, without a covariant form for the energy-momentum exchange, we cannot compute momentum transfer and therefore the perturbations. As a consequence we cannot construct and test  a consistent cosmological model  (see also \cite{Nunes:2022bhn, Ghedini:2024mdu, Saha:2026puc, Richarte:2026cza}).

In \cite{Valiviita:2008iv} the dark energy was modelled as a fluid with constant equation of state $w$, but with sound speed $c_{\rm s}=1$. The constant $w$ fluid was shown to be unphysical,  leading to a late-time instability in the perturbations. Such problems can be avoided by using a physically self-consistent model of dark energy, such as quintessence (or other scalar fields derived from a Lagrangian, e.g. \cite{Pourtsidou:2013nha}). An interacting quintessence dark energy model was introduced in \cite{Amendola:1999er} (see also \cite{Chamings:2019kcl, Gomez-Valent:2020mqn, Gomez-Valent:2026ept}). In \cite{Amendola:1999er} the model had no momentum exchange in the dark energy frame. Many subsequent models are designed to have pure momentum transfer in the CDM frame, in order to preserve the standard evolution of CDM background density.
Here we consider instead a model in which the Equivalence Principle is obeyed by CDM -- which is achieved by an interaction with no momentum transfer in the CDM frame.

A key property of quintessence dark energy in interacting models is that the scalar field dynamics are self-consistently determined. In particular, and crucially, the speed of sound is $c_s=1$ regardless of the potential. Furthermore, the 4-velocity and rest frame of quintessence are physically defined. By contrast, if dark energy models are specified only via their equation of state, then: 
\begin{itemize}
    \item the speed of sound must be imposed by hand and there is no physical basis for this;
    \item the dark energy density and pressure perturbations are typically ignored -- in particular, the non-adiabatic pressure perturbations that are necessary for causal evolution \cite{Valiviita:2008iv} are overlooked;
    \item the dark energy 4-velocity and its rest frame do not follow from a self-consistent DE model. 
\end{itemize}

In this work, we formulate and investigate a self-consistent and covariant interacting dark sector model where cold dark matter exchanges energy-momentum with quintessence dark energy, with zero momentum transfer in the CDM rest frame. We derive the perturbation equations and then the background equations, and confront the model with CMB distance priors, DESI DR2 BAO, Pantheon+ supernovae, and redshift-space distortion  measurements from SDSS and DESI. 

The paper is structured as follows. In \autoref{sec:covariant_form}, we present the covariant formulation of the interacting dark sector and derive the linear perturbation equations in Newtonian gauge.  Then we determine the background cosmological evolution. 
In \autoref{sec:autonomous_system}, we cast both the background and perturbation equations into an autonomous dynamical system of dimensionless variables. For the perturbations, we use an approximation on sub-horizon scales.
We describe the observational datasets employed to constrain the model in \autoref{sec:data}, comprising CMB distance priors, DESI DR2 BAO, Pantheon+ supernovae, and growth-rate measurements from SDSS and DESI. Our cosmological constraints and model comparisons with $\Lambda$CDM and $w_0w_a$CDM are presented and discussed in \autoref{sec:results}, and our conclusions are summarised in \autoref{sec:conclusion}. 

Throughout this work, we adopt a metric signature of $(- + + +)$, and use natural units ($c,\hbar =1$). Greek letters $\mu, \nu, \cdots$ are  spacetime indices and  $i,j, \cdots$ label spatial  indices. The labels $\mathrm{A= B, C, Q, R}$ refer to baryons, CDM, quintessence and radiation, respectively.


\section{Covariant formulation of the interacting dark sector} 
\label{sec:covariant_form}

We use the covariant formulation of the interacting dark sector that is presented in  \cite{Valiviita:2008iv} (their section 2).
Here we consider an interacting dark sector composed of pressureless CDM and quintessence dark energy. The interaction is introduced covariantly through an interaction four-vector, allowing the two dark components to exchange energy-momentum while preserving the  conservation of the total energy--momentum tensor: 
\begin{align} 
&\nabla_\nu T^{\mu\nu}_{\sc} = J^\mu_{\sc} = - J^\mu_{\sq}=-
\nabla_\nu T^{\mu\nu}_{\sq}  \quad \Rightarrow \quad 
\nabla_\nu \big(T^{\mu\nu}_{\sc} + T^{\mu\nu}_{\sq}\big) = 0 \, . \label{eq:genConseqts}
\end{align}
Baryons are not coupled to dark energy, consistent with the Equivalence Principle and local gravity tests. They obey a separate conservation, $\nabla_\nu T^{\mu\nu}_{\sb}=0$. We neglect radiation at the late times that we consider -- except when we check that the early-time background behaviour of the model is regular and when we use CMB distance priors.

Since there is no momentum transfer in the CDM frame, the interaction four-vector must be aligned with the CDM four-velocity, $J^\mu_{\sc}=-J^\mu_{\sq} \propto U^\mu_{\sc}$.
The proportionality factor is chosen so that (1)~the interaction is negligible at early times and becomes increasingly significant at late times; (2)~the time evolution of the interaction is linked to the covariant expansion rate of CDM worldlines, $\nabla_\mu U^\mu_{\sc}\equiv \Theta_{\sc}$. A model that satisfies these requirements is 
\begin{equation} 
J^\mu_{\sc} = {E_{\sc}}\,  U_{\sc}^{\mu} = -J^\mu_{\sq}
\quad \text{where} \quad  {E_{\sc}}= \xi \,\Theta_{\sc}\,\frac{\rho_{\sc}} {\left(1 + \rho_{\sc}/\rho_{\sq}\right)^2} 
\, . \label{eq:Qcov}
\end{equation}
Here  $\xi$ is a constant dimensionless interaction parameter and $E_{\sc}$ is the energy transfer rate in the CDM rest frame. Since $J^{\mu}$ is parallel to $U_{\sc}^\mu$, its projection orthogonal to the CDM four-velocity vanishes identically. Consequently,  in the CDM rest frame the interaction describes a pure energy transfer  with no momentum transfer. Note that  energy transfer rate and  momentum transfer rate are the time and space components of  a four-vector, i.e. the interaction four-vector. Only the four-vector is independent of frame (since it is covariant)   -- its components depend on the frame.


\subsection{Perturbed energy-momentum tensors}
\label{subsec:perturbedP}

In order to investigate the evolution of cosmic structures, we now consider linear scalar perturbations around a spatially flat FLRW background. We use the Newtonian gauge, in which the perturbed line element is  
\begin{align}
ds^2 =  -  (1 + 2\Phi) dt^2 + a^2  (1 - 2\Psi) d\bm{x}^2  \, , \label{eq:pertFLRWmetric}
\end{align}
where $\Phi, \Psi$ are the Bardeen gravitational potentials. 

The perturbation equations at late times require the energy-momentum tensors of  CDM, baryons and quintessence. 
A general energy-momentum tensor has the form
\begin{align}
   T^{\mu\nu}_{\sa}=(\rho_{\sa}+P_{\sa}) U^{\mu}_{\sa}\, U^{\nu}_{\sa}+ P_{\sa} g^{\mu\nu} +\pi^{\mu\nu}_{\sa}+q^{\mu}_{\sa}\, U^{\nu}_{\sa} + q^{\nu}_{\sa}\, U^{\mu}_{\sa} \,.
\end{align}
In the late-time universe on linear scales, we can neglect anisotropic stress, $\pi^{\mu\nu}_{\sa}=0$. We are free to choose the 4-velocity $U^{\mu}_{\sa}$. 
For each component, we choose the rest-frame 4-velocity, in which there is no momentum density flux, i.e., $q_{\sa}^\mu=0$, so that
\begin{align} 
 T^{\mu\nu}_{\sa}=(\rho_{\sa}+P_{\sa}) U^{\mu}_{\sa}\, U^{\nu}_{\sa}+ P_{\sa} g^{\mu\nu} \quad \Rightarrow \quad T_{\sa}^{\mu\nu} U^{\sa}_{\nu}=-\rho_{\sa} U_{\sa}^\mu \,. \label{rf}
\end{align}

A physical 3-velocity at first order in Newtonian gauge is the rate of change of the physical separation after subtracting the Hubble velocity:
\begin{align}
    v^i =\frac{d (ax^i)}{dt} - H (ax^i) = a \frac{d x^i}{d t} \,.
\end{align}
It follows that any 4-velocity at linear order is of the form $U^\mu =(1-\Phi\,,\, dx^i/dt) =(1-\Phi\,,\, v^i/a)$. Thus the
4-velocities in \autoref{rf}, at first order in scalar perturbations, are given by
\begin{align} 
  U_{\sa}^\mu = \left(1 - \Phi, \;   a^{-1} \partial^i v_{\sa}  \right) \, , \label{ua} 
\end{align}
where $v_{\sa}$ is the velocity potential. These four-velocities define the rest frame $q_{\sa}^\mu=0$ for each component. In the case of quintessence,  \autoref{ua} holds as follows.

The quintessence rest frame is given by $\varphi=\,$constant. Thus the four-velocity is aligned with the normal $\nabla^\mu\varphi$ to constant-$\varphi$ surfaces. Since $\varphi=\,$constant must be spacelike, $\nabla^\mu \varphi$ must be timelike, so that $\nabla_\alpha \varphi \nabla^\alpha \varphi<0$.  Then the future-pointing four-velocity is 
\begin{equation}
U^\mu_{{\sq}} =- \frac{ \, \nabla^\mu \varphi} {({-\nabla_\alpha \varphi \nabla^\alpha \varphi})^{1/2}} \, ,
\end{equation} 
where $\varphi =\bar\varphi+\delta\varphi$.
It follows that the velocity potential is
\begin{align} 
v_{\sq}= - \frac{\delta\varphi}{a\,\dot{\bar{\varphi}}} \, , \label{vq} 
\end{align}
where we assume, without loss of generality, that $\bar\varphi$ increases to the future, $\dot{\bar{\varphi}}>0$. Note that we do not need the explicit form of $v_{\sq}$ given in \autoref{vq}, since we solve directly for the velocity potentials $v_{\sa}$ using the Einstein and conservation equations.

Pressureless matter and quintessence both have zero anisotropic stress, and thus their energy-momentum tensors are of the form \autoref{rf}. 
For quintessence
\begin{align} 
\rho_{{\sq}} &=  - \frac{1}{2} \, \nabla_{\alpha} \varphi \, \nabla^{\alpha} \varphi + V \, , \label{rq} 
\\ 
P_{{\sq}} &= - \frac{1}{2} \, \nabla_{\alpha} \varphi \, \nabla^{\alpha} \varphi - V \, , \label{pq}
\end{align}
where $V(\varphi)$ is the potential. The perturbed energy density and pressure are
\begin{align} 
\delta{\rho}_{{\sq}} &= -  {\dot{\bar{\varphi}}}^{2}\,\Phi + \dot{\bar{\varphi}} \, (\dot{\delta{\varphi}}) + \frac{d\bar{V}}{d\bar\varphi} \, \delta{\varphi} \, , \label{drq}
\\ 
\delta{P}_{{\sq}} &= - {\dot{\bar{\varphi}}}^{2}\,\Phi  + \dot{\bar{\varphi}} (\dot{\delta{\varphi}}) - \frac{d\bar{V}}{d\bar\varphi} \, \delta{\varphi} \, , \label{dpq}
\end{align}
In the rest frame $\delta\varphi=0$, so that the speed of sound of quintessence is given by \cite{Valiviita:2008iv} 
\begin{align} 
    c_{\rm{s},\sq}^2 \equiv \frac{\delta{P}_{{\sq}}}{\delta{\rho}_{{\sq}}}\bigg|_{\rm{rest~frame}}=1 \, . \label{csq}
\end{align}


\subsection{Perturbed Einstein and conservation equations}
\label{subsec:Einstein}

The Einstein field equations show that vanishing anisotropic stress implies
\begin{equation}
\Psi  =  \Phi \, .
\end{equation} 
The Poisson and Bardeen equations are
\begin{align}
\frac{{\nabla^2 \Phi}}{a^2}  - 3 H  \dot\Phi - 3 H^2 \Phi   &= 4 \pi G { \,{\textstyle\sum}_{\sa}\delta\rho_{\sa} } 
\notag
\\
&= 4 \pi G
\big(\bar{\rho}_{\sc} \delta_{\sc} + \bar{\rho}_{\sb} \delta_{{\sb}}+\bar{\rho}_{\sq} \delta_{\sq} \big)
= 4 \pi G {\big( \bar{\rho}_{\sm} \delta_{\sm} +\bar{\rho}_{\sq} \delta_{\sq} \big)}
\, , \label{eq:ttPertEins} 
\\
\ddot\Phi + 4 H \dot\Phi + \left( 2\dot H + 3 H^2\right) \Phi &= 4 \pi G \,{{\textstyle\sum}_{\sa}\delta P_{\sa}}  
= 4 \pi G \, \delta P_{\sq}  \, , \label{eq:iiPertEins}
\end{align}
where    
$\delta_{\sa} = \delta \rho_{\sa}/\bar \rho_{\sa} $ and  ${\rho}_{\sm} = {\rho}_{{\sb}}+{\rho}_{\sc}$  is the total matter density.
The Einstein momentum constraint is
\begin{align}
\partial_{i}\big( \dot \Phi + H \Phi\big) = - 4 \pi G\,a\, \partial_i  \big[\bar{\rho}_{\sm} v_{\sc} + {\bar{\rho}_{\sq}\big(1 + w_{\sq}  \big)}v_{\sq}\big] \, .
\label{eq:tiPertEins}
\end{align} 

In \autoref{eq:ttPertEins}, we have assumed that $v_{\sb}= v_{\sc}$, i.e. that baryons move with the CDM. This is consistent with the nature of the CDM--quintessence interaction, which has no momentum transfer in the CDM frame, so that the CDM velocity is unchanged by the interaction. Since CDM dominates gravitationally, it follows that baryons have the CDM velocity, on scales where they remain cold. 

In \autoref{eq:iiPertEins} the term $\delta P_{\sq}$ needs to be related to $\delta \rho_{\sq}$. In the rest frame, this relation is \autoref{csq}. In order to find the relation in the Newtonian gauge, we make a gauge transformation from the rest frame to the Newtonian gauge, $x^\mu \to x^\mu + (\delta t_{\sq}, \delta x^i_{\sq})$, which gives \cite{Valiviita:2008iv}: 
\begin{align}
    \delta P_{\sq} &= \delta P_{\sq} \big|_{\rm rf} - \dot {\bar P}_{\sq} \,\delta t_{\sq} \, , \label{pgt} 
    \\
    \delta \rho_{\sq} &= \delta \rho_{\sq}\big|_{\rm rf} - \dot {\bar \rho}_{\sq}\, \delta t_{\sq} \, , \label{rgt}
    \\
   v_{\sq} &= v_{\sq}\big|_{\rm rf} + \frac{\delta t_{\sq}}{a} \, . \label{vqrt}
\end{align}
In the rest frame $v_{\sq}$ vanishes and thus \autoref{vqrt} gives $\delta t_{\sq} = a v_{\sq}$. Substituting this into \autoref{pgt} and \autoref{rgt}, we find that
\begin{align} 
    \delta P_{\sq} = c_{\rm{s},\sq}^2 \delta \rho_{\sq} +\big(c_{\rm{s},\sq}^2- c_{\rm{a},\sq}^2 \big) a\,\dot {\bar \rho}_{\sq} v_{\sq} \, , \label{dpqrew}
\end{align}
where the `adiabatic speed of sound' is defined by
\begin{align} 
    c_{\rm{a},\sq}^2\equiv \frac{\dot {\bar P}_{\sq}}
    {\dot {\bar \rho}_{\sq}} = w_{\sq} + \frac{\dot w_{\sq}}{\dot {\bar \rho}_{\sq}/ {\bar \rho}_{\sq}} \, . \label{dcaq}
\end{align}

In order to derive the perturbed conservation equations, we need the expression for the interaction 4-vector at linear order.
First we define the total rest frame by $T^\mu_\nu U^\nu =- \rho\, U^\mu$, where $T^{\mu\nu}$ is the total energy-momentum tensor and $\rho=\Sigma_{\sa}\rho_{\sa}$ is the total energy density. Then   the total  rest-frame 4-velocity is given by  
\begin{align} 
    U^\mu = (1-\Phi,\, a^{-1}\, \partial^i v) \quad \text{where} \quad 
     v = (\rho+P)^{-1}{\textstyle\sum}_{\sa}{\bar\rho_{\sa}(1 + w_{\sa})} v_{\sa} \, . \label{totu}
\end{align}
The interaction 4-vectors can be written covariantly, using the total rest frame four-velocity, as  \cite{Valiviita:2008iv}
\begin{align} 
J_{\sa}^\mu = E_{\sa} U^\mu + F_{\sa}^\mu \quad \text{where} \quad    F_{\sa}^\mu U_\mu=0 \, . \label{jamu}
\end{align}
The following balance conditions express total energy-momentum conservation:
\begin{align}\label{jbal}
    {\textstyle\sum}_{\sa} J_{\sa}^\mu = {\textstyle\sum}_{\sa} E_{\sa}= 
    {\textstyle\sum}_{\sa} F_{\sa}^\mu= 0 \,.
\end{align}
From \autoref{totu} and \autoref{jamu} we get
\begin{align} 
   J_{\sa}^\mu = \big[\bar E_{\sa}(1-\Phi) + \delta E_{\sa} \,, ~a^{-1}\, \partial^i \big(\bar E_{\sa} \, v + f_{\sa} \big)\big] \quad
    \text{with} \quad F_{\sa}^\mu = \big(0 \,, \, a^{-1}\,\partial^i f_{\sa} \big) \, .  \label{jamu2}
\end{align}
By comparing \autoref{jamu2} with $J_{\sc}^\mu = E_{\sc}U_{\sc}^\mu$, we find
\begin{align} \label{fc}
    f_{\sc} = \bar E_{\sc} (v_{\sc}-v) = -f_{\sq}\,.
\end{align}
From \autoref{eq:Qcov}, we obtain
\begin{align}
    \frac{\delta E_{\sa}} {\bar{E}_{\sa}} = \left(\frac{\bar\rho_{\sq}-\bar\rho_{\sc}}{\bar\rho_{\sc}+\bar\rho_{\sq}}\right) \delta_{\sc}+\frac{2\bar\rho_{\sc}}{(\bar\rho_{\sc}+\bar\rho_{\sq})}\,\delta_{\sq} -\frac{1}{3H} \left(\frac{k^2}{a}\,v_{\sc}+3\dot\Phi+3H \Phi\right)  \, . \label{eq:deltaEA}
\end{align}

The perturbed conservation equations are given in \cite{Valiviita:2008iv}, their Eqs. (30, 31) (see also \cite{Malik:2004tf}).
This leads to 
\begin{align} 
&\quad\dot \delta_{\sa}+3H \big(c^2_{\rm{s},\sa}-w_{\sa} \big) \delta_{\sa} - (1+w_{\sa}) \frac{k^2}{a} v_{\sa} -3(1+w_{\sa}) \dot\Phi \notag
\\
& \quad -3H\big[3H(1+w_{\sa})\big(c^2_{\rm{s},\sa}-w_{\sa} \big) + \dot w_{\sa} \big]a v_{\sa} = \frac{\bar E_{\sa}}{\bar \rho_{\sa}} \big[\Phi - \delta_{\sa} -3H \big(c^2_{\rm{s},\sa}-w_{\sa} \big)av_{\sa} \big]
+\frac{\delta E_{\sa}}{\bar\rho_{\sa}} \, , \label{deladot}
\\  
&\quad \dot v_{\sa} + H\big(1 -3c^2_{\rm{s},\sa}\big) v_{\sa} + \frac{c^2_{\rm{s},\sa}}{a(1+w_{\sa})} \delta_{\sa} + \frac{\Phi}{a} = \frac{\bar E_{\sa}}{(1+w_{\sa})\bar \rho_{\sa}} \big[v -\big(1+ c^2_{\rm{s},\sa}\big)v_{\sa} \big] + \frac{f_{\sa}}{(1+w_{\sa})\bar\rho_{\sa}} \, . \label{vadot} ~~~ 
\end{align}
Note that \autoref{fc} reduces the right-hand side of \autoref{vadot} to zero in the case of CDM: 
\begin{align}
    \dot v_{\sc} + H v_{\sc} + \frac{\Phi}{a} = 0 \, . \label{vadot2}
\end{align}
The CDM momentum evolution, and hence the velocity,  is unaffected by the interaction, as it must be in our model.


\subsection{Background equations} 
\label{sec:background}

In this section, we derive the background evolution of the interacting dark sector in a spatially homogeneous and isotropic universe. The interaction introduced modifies the energy conservation equations of CDM and dark energy, while baryons and radiation are unaffected.

The spatially flat FLRW metric is $ds^2 = - dt^2 + a^2 d\bm{x}^2$ and the background four-velocities are all equal,  $\bar U^{\mu}_{\sa} = \delta^\mu_0$, with
expansion rate $\nabla_\mu \bar U^\mu_{\sa} = \bar\Theta
= 3H$. The background interaction reduces to energy exchange,   
\begin{equation}
\bar{J}^{\mu}_{\sc} ={\bar E_{\sc}} \delta^\mu_0=-\bar{J}^{\mu}_{\sq} \quad \text{where} \quad
{\bar E_{\sc}} = 3  \xi H\,
\frac{\bar{\rho}_{\sc}}{\left(1+\bar{\rho}_{\sc}/\bar{\rho}_{\sq}\right)^2} \, .\label{eq:interEc}
\end{equation}
Then
\begin{align}
\dot{\bar{\rho}}_{\sc} + 3 H \bar{\rho}_{\sc} &= {\bar E_{\sc}} \, ,  \label{eq:dm_conservation}
\\
\dot{\bar{\rho}}_{\sq} + 3 H (1+w_{\sq}) \bar{\rho}_{\sq} &= - {\bar E_{\sc}} \, .  \label{eq:de_conservation}
\end{align}
The equation of state of thawing quintessence may be parametrised to a good approximation as 
\begin{equation}
 w_{\sq}(z) = -1 + \frac{2(1 + w_{0})}{2 + z} \, , \qquad w_{0} = w_{\sq}(0) \, .
\end{equation}

The baryons are assumed to be cold on the scales of interest and thus $\bar{\rho}_{\sb} = \bar{\rho}_{{\sb},0}(1+z)^3$. The background Einstein field equations at late times are 
\begin{align}
H^{2}(z) & = \frac{8 \pi G}{3} \big(\bar\rho_{\sc} + \bar\rho_{\sb} + \bar\rho_{{\sq}} \big) \, , \label{eq:Hsqr}
\\
2 \dot{H} + 3 H^{2}  &= - 8 \pi G \,\bar\rho_{\sq} w_{\sq} \, , \label{eq:dotHsqrterm}
\end{align}
where $\bar\rho_{\sc}(z)$ and $\bar\rho_{\sq}(z)$
are determined by \autoref{eq:dm_conservation} and \autoref{eq:de_conservation}.


\section{Solving the Einstein and conservation equations
}
\label{sec:autonomous_system}


\subsection{Background}

Using the dimensionless density parameters
$\Omega_{\sa} \equiv {8\pi G\bar\rho_{\sa}}/{(3H^2)}$,
the Friedmann constraint gives $\Omega_{\sc} = 1 - \Omega_{\sb} - \Omega_{\sq}$. Only two of the $\Omega_{\sa}$ are independent.
We use $N=\ln a=-\ln(1+\bar z)$ as the independent variable, with a prime denoting $d/dN$. The conservation equations give
\begin{align}
\Omega_{\sb}' &= 3w_{\sq}\Omega_{\sb}\Omega_{\sq} \, ,
\\
\Omega_{\sq}' &= 3w_{\sq}\Omega_{\sq}(\Omega_{\sq}-1) - 3\xi
\frac{(1 - \Omega_{\sb} - \Omega_{\sq})\Omega_{\sq}^{2}}{(1-\Omega_{\sb})^{2}} \, ,
\\
w_{\sq}' &= \frac{(1+w_{\sq})(1+2w_0-w_{\sq})}{2(1+w_0)} \,.
\label{eq:dim_autonomous}
\end{align}
Once the system is solved, the Hubble expansion rate can be reconstructed from the baryon density parameter via $H^2(z)\Omega_{\sb}(z) = H_0^2 {\Omega_{{\sb},0}(1+z)^3}$.

The comoving, Hubble and luminosity distances are
\begin{equation}
D_C(z)=\int_0^z\frac{d\tilde z}{H(\tilde z)} \,,
\quad
D_H(z)=\frac{1}{H(z)} \,,
\quad
D_L(z)=(1+z)D_C(z) \,.
\label{eq:dim_distances}
\end{equation}

We consider two initial epochs,`in' and `$i$', as described in \autoref{tab:initial_epochs}.
\begin{table}[H]
\centering
\caption{Initial epochs used in the background and perturbation
evolution.}
\label{tab:initial_epochs}
\begin{tabular}{cccc}
\hline
Era~~~ & ~~~Scale factor~~~ & ~~~Redshift~~~ & ~~~$N=\ln a$~~~ \\
\hline
 Radiation domination
& $a_{\rm in}=10^{-7}$ & $z_{\rm in}\approx 10^7$
& $N_{\rm in}\approx -16.12$ \\
 Matter domination
& $a_i\approx 0.05$ & $z_i=20$
& $N_i\approx -3.04$ \\
\hline
\end{tabular}
\end{table}

\noindent For the background evolution without radiation, we use the initial conditions at $z_i=20$, with five free parameters $\{b_i,q_i,w_0,\xi,H_0\}$, where
\begin{equation}
b_i=\log_{10}\Omega_{{\sb},i} \, ,
\qquad
q_i=\log_{10}\Omega_{{\sq},i} \, .
\end{equation}
The initial dark-energy equation of state is
\begin{equation}
w_{{\sq},i} = -1+\frac{2(1+w_0)a_i}{1+a_i} \, .
\label{eq:dim_wQi}
\end{equation}

When the CMB distance prior is included, radiation is retained in the background evolution, which is initialized at $a_{\rm in}=10^{-7}$. In this case, the free parameters are $\{r_{\rm in},b_{\rm in},q_{\rm in},w_0,\xi,H_0\}$, where
\begin{equation}
r_{\rm in}=\log_{10}(1-\Omega_{{\sr}, \rm{in}}) \, ,
\qquad
b_{\rm in}=\log_{10}\Omega_{{\sb},\rm in} \, ,
\qquad
q_{\rm in}=\log_{10}\Omega_{{\sq},\rm in} \, .
\label{eq:initial_rad}
\end{equation}
We omit the radiation-extended background evolution equations here, since radiation is neglected in the perturbation equations of our main analysis.
The full autonomous system including radiation is presented in \autoref{app:radiation_background} for completeness.

\subsection{Perturbations}

The scales of observational data are typically $k\gg aH$. We therefore use a sub-horizon approximation,  neglecting terms that are of order $a^2H^2|\delta|/k^2$.
The resulting evolution equations for baryon and CDM density perturbations, and consequently their growth rate, are scale-independent:
\begin{align}
\ddot\delta_{\sb} + 2H \dot\delta_{\sb} - 4\pi G \left(\bar\rho_{\sb}\delta_{\sb} + \bar\rho_{\sc}\delta_{\sc}\right) &= 0 \, ,
\label{eq:QSbaryongrowth} 
\\
\dot\delta_{\sc} - \left[1 - \xi\frac{\bar\rho_{\sq}^{\,2}}{(\bar\rho_{\sc} + \bar\rho_{\sq})^2}\right] \dot\delta_{\sb} + 6\xi H\frac{\bar\rho_{\sc}\bar\rho_{\sq}^{\,2}}{(\bar\rho_{\sc} + \bar\rho_{\sq})^3} \delta_{\sc}  &= 0 \, . \label{eq:QSCDMgrowth}
\end{align}

This corresponds to the first-order system
\begin{align}
\delta_{\sb}' &= X \, ,
\\
X' &= -\frac{1}{2}(1- 3w_{\sq}\Omega_{\sq})X + \frac{3}{2}\big[\Omega_{\sb}\delta_{\sb} + (1-\Omega_{\sb} -\Omega_{\sq})\delta_{\sc}\big] 
\\
\delta_{\sc}' &= \left[1-\xi\frac{\Omega_{\sq}^2}{(1-\Omega_{\sb})^2}\right]X - 6\xi\frac{(1-\Omega_{\sb}-\Omega_{\sq})\Omega_{\sq}^2}{(1-\Omega_{\sb})^3}\delta_{\sc} \, .
\end{align}
The total matter density contrast and its logarithmic growth rate are 
\begin{equation}
\delta_{\sm} = \frac{\Omega_{\sb}\delta_{\sb} +\Omega_{\sc}\delta_{\sc}}
{\Omega_{\sb}+\Omega_{\sc}} \, ,
\qquad
f = \frac{\delta_{\sm}'}{\delta_{\sm}} = \frac{D'}{D} \, ,
\qquad
D = \frac{\delta_{\sm}}{\delta_{{\sm},0}} \, . \label{eq:fsigma8ofz}
\end{equation}
The clustering measure is
$\sigma_8(z)=\sigma_{8,0} D(z)$ and 
\begin{equation}
(f\sigma_8)(N) \equiv f(N)\sigma_8(N) = \sigma_{8,0}\,D'(N) \, , \label{eq:fsigma8} 
\end{equation}
where
\begin{equation}
D^{\prime}\,\delta_{\sm,0} = \frac{\Omega_{\sb}\delta_{\sb}^{\prime} + \Omega_{\sc}\delta_{\sc}^{\prime}}{\Omega_{\sb} + \Omega_{\sc}} + \left[\frac{\Omega_{\sb}^{\prime}}{\Omega_{\sb} + \Omega_{\sc}} + \frac{\Omega_{\sb} \Omega_{\mathrm{\sq}}^{\prime}}{(\Omega_{\sb} +\Omega_{\sc})^{2}}\right] \big(\delta_{\sb} - \delta_{\sc}\big) \, .  
\end{equation}
The initial conditions follow from the assumption of a matter-dominated model at high redshift, so that $\Phi_i=\,$ constant, together with the adiabatic initial condition, $\delta_{{\sb},i}= \delta_{{\sc},i}$.


\section{Observational datasets}
\label{sec:data}


\subsection{Background data}


\subsection*{Baryon Acoustic Oscillations}

Measurements of BAO from DESI DR2 provide the comoving angular diameter distance $D_M(z)$, the Hubble distance $D_H(z)$, and the volume-averaged distance $D_V(z)$, reported in units of the comoving sound horizon at the drag epoch $r_d$:
\begin{align}
    \widetilde{D}_M(z) = \frac{D_M(z)}{r_d}, \quad
    \widetilde{D}_H(z) = \frac{D_H(z)}{r_d}, \quad
    \widetilde{D}_V(z) = \frac{D_V(z)}{r_d} \equiv \frac{\left[ z D_M(z)^2 D_H(z) \right]^{1/3}}{r_d} \, .
\end{align}


\subsection*{Type Ia Supernovae } 

SN Ia  data from the Pantheon+ sample provide measurements of the apparent peak magnitude $m_B(z)$, related to the luminosity distance $D_L(z)$ via
\begin{align}
    m_B(z) = M_B + 5 \log_{10} \left[ \frac{D_L(z)}{\text{Mpc}} \right] + 25 \, , 
\end{align}
where $M_B$ is the absolute peak magnitude of the supernovae.


\subsection*{Early-time cosmological probe -- CMB distance prior}

When including the CMB distance prior, we retain radiation consistently throughout the background evolution, from the initial epoch to the present. The present-day physical radiation density is defined as $\omega_{{\sr},0} \equiv \Omega_{{\sr},0} h^2$, where $h \equiv H_0/(100\,{\rm km\,s^{-1}\,Mpc^{-1}})$. Assuming standard radiation physics, we have
\begin{equation}
\omega_{\gamma,0} = 2.473\times10^{-5}
\left(\frac{T_{\rm CMB}}{2.7255\,{\rm K}}\right)^4 \, ,
\qquad
\omega_{{\sr},0} = \omega_{\gamma,0}
\left[1+\frac78\left(\frac4{11}\right)^{4/3}N_{\rm eff}\right] \, . \label{eq:omega_R_gamma}
\end{equation}
We fix $T_{\rm CMB}=2.72548\,{\rm K}$ \cite{Fixsen:2009ug} and adopt $N_{\rm eff}=3.0440\pm0.0002$ \cite{Bennett:2020zkv}. These values yield a reference physical radiation density of
\begin{equation}
\omega_{{\sr},0}=(4.18244\pm0.00011)\times10^{-5} \, .
\end{equation}
obtained by propagating the uncertainty in $N_{\rm eff}$ while keeping $T_{\rm CMB}$ fixed. We then impose this as a Gaussian constraint.
Consequently, we also have
\begin{equation}
\omega_{\gamma,0}=2.47293\times10^{-5} \, .
\end{equation}

The CMB distance prior is defined in terms of the parameter vector $(\theta_\ast,\omega_{{\sb},0},\omega_{{\sm},0})$, where $\omega_{{\sb},0} = \Omega_{{\sb},0}h^2$ and $\omega_{{\sm},0} = \Omega_{{\sm},0}h^2$. The acoustic angular scale at photon decoupling is $\theta_\ast = r_s(z_\ast)/D_{\rm M}(z_\ast)$, where we fix $z_\ast = 1089$.

We adopt the standard Gaussian CMB distance prior as an approximation. Since the prior is derived assuming standard matter evolution, its applicability to interacting dark-energy models requires caution. A validation against the full CMB likelihood is beyond the scope of the present study and is left for future work.

We specify the initial conditions at $a_{\rm in} = 10^{-7}$ and numerically evolve the radiation-extended background equations to the present epoch.

The sound horizon is defined by
\begin{equation}
r_s(a) \approx 
\frac{a_{\rm in}}{100\sqrt{3\omega_{{\sr},0}}} + \int_{a_{\rm in}}^a \frac{c_s(\tilde a)}{\tilde a^2H(\tilde a)}\,d\tilde a \, , \label{eq:rs_decoupling}
\end{equation}
where the sound speed in the tightly coupled baryon--photon fluid is
\begin{equation}
c_s(a) = \frac{1}{\sqrt{3[1+R_{\rm b}(a)]}},
\qquad
R_{\rm b}(a) = \frac{3\rho_{\sb}(a)}{4\rho_{\gamma}(a)} = \frac{3\omega_{{\sb},0}}{4\omega_{{\gamma},0}}\,a \, .
\end{equation}
The approximation in \autoref{eq:rs_decoupling} is valid because we considered $a_{\rm ini}$ in the deep radiation-dominated era.
The first term  accounts for the contribution from $a=0$ to $a = a_{\rm ini}$, while the subsequent evolution is computed numerically.
The sound horizon at the drag epoch, $r_d = r_s(z_d)$, is obtained from the same solution, with $z_d = 1060$.


\subsection{Perturbation data}


\subsection*{SDSS $f \sigma_8$ data}

We use six measurements of $(f\sigma_8)(z)$ from the Sloan Digital Sky Survey (SDSS), including BOSS and eBOSS. These measurements cover the redshift range $0.15\leq z\leq1.48$. We use the RSD-only results reported by the SDSS collaboration \citep{eBOSS:2020yzd}. The measurements are obtained from the Main Galaxy Sample, BOSS galaxies, luminous red galaxies, emission-line galaxies, and quasars. We neglect correlations between the measurements and with other cosmological observables. A more complete treatment, including the covariance matrices and possible correlations with BAO measurements, is left for future work.

\subsection*{DESI $f \sigma_8$ data}

We consider seven measurements of the growth observable $(f\sigma_8)(z)$ from the DESI. Six measurements are taken from the DESI DR1 full-shape galaxy clustering analysis \citep{DESI:2024jxi} (Table 9 and Fig. 14), covering the redshift range $0.295\leq z\leq1.491$. We also include the peculiar-velocity measurement $(f\sigma_8)(0.07)=0.450\pm0.055$ \citep{Qin:2025rwz}.
We use a diagonal Gaussian likelihood, neglecting correlations among these measurements and with other observables. A more rigorous treatment using the official DESI likelihood and covariance matrices, together with a consistent model comparison, is left for future work.


\section{Results} 
\label{sec:results}

We first constrain the background model using the CMB distance prior, DESI DR2 BAO and Pantheon+ observations described in \autoref{sec:data}. The background evolution is initialized at $a_{\rm in}=10^{-7}$, corresponding to $z_{\rm in}\approx10^7$, as summarized in \autoref{tab:initial_epochs}. At this epoch, radiation dominates the expansion and must be included in the background equations. The model is described by the seven parameters $\{r_{\rm in},b_{\rm in},q_{\rm in},w_0,\xi,H_0\}$ (see \autoref{eq:initial_rad}). We solve the background equations numerically from $a_{\rm in}$ to the present epoch and use the resulting expansion history to calculate the observables entering the likelihood. The posterior distributions are obtained using a Markov Chain Monte Carlo (MCMC) analysis.

\begin{figure}[H]
\centering
\includegraphics[width=0.8\linewidth]{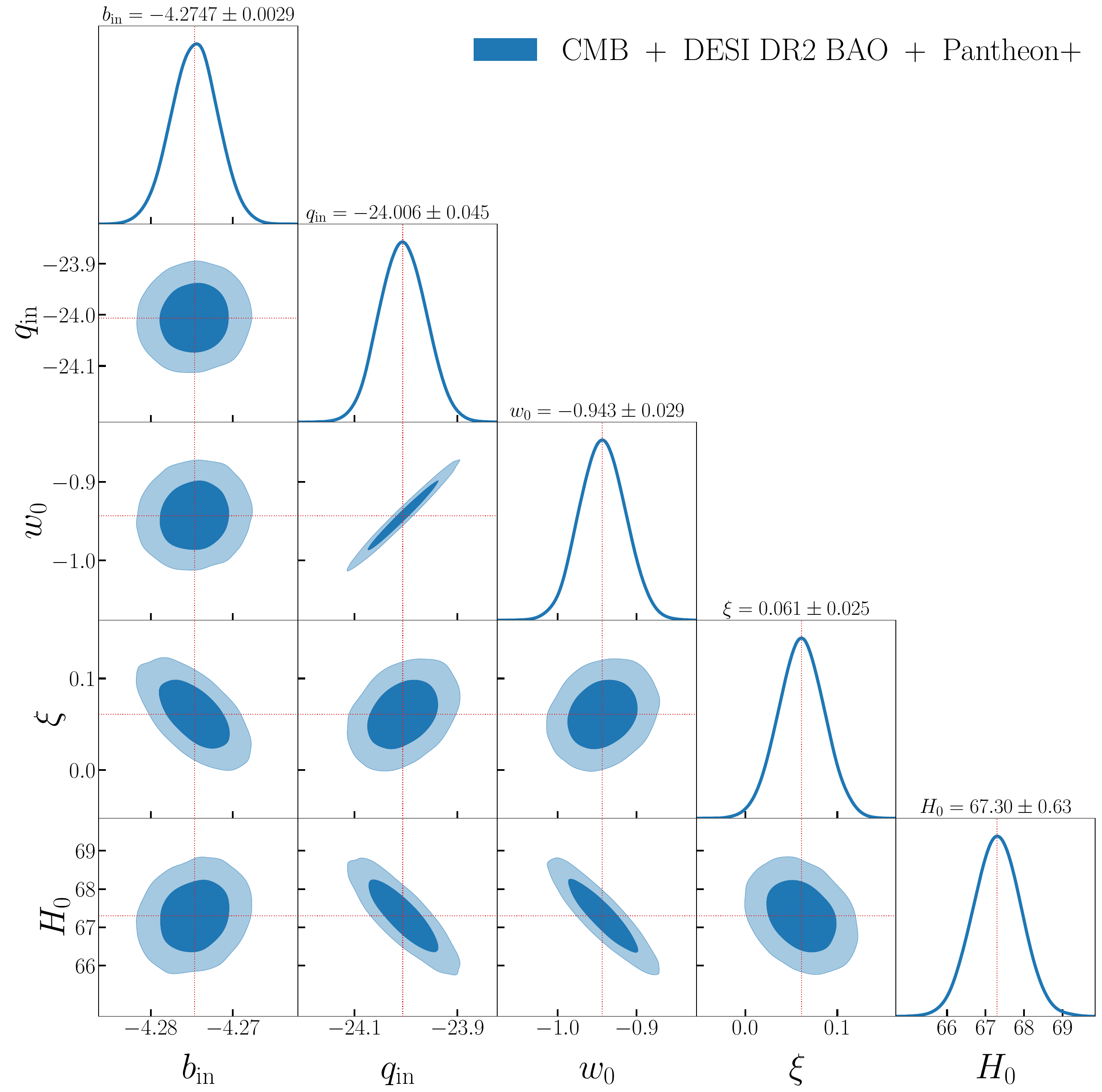} \caption{Background only: Triangle plot showing the marginalized posterior distributions and the 68\% and 95\% credible regions for CMB + DESI DR2 BAO + Pantheon+ constraints. \label{fig:triangle_background_1st}}
\end{figure}

\autoref{fig:triangle_background_1st} shows the marginalized posterior distributions and the 68\% and 95\% credible regions for five selected background parameters. The corresponding plot including all the parameters used in the background likelihood is presented in Figure~\ref{fig:triangle_background_full} in \autoref{app:radiation_background}. We obtain
\begin{align}
 H_0=67.30\pm0.63\,{\rm km\,s^{-1}\,Mpc^{-1}}\,, \quad w_0=-0.943\pm0.029\,, \quad \xi=0.061\pm0.025\,,  
\end{align}
and the initial density parameters are constrained to $b_{\rm in}=-4.2747\pm0.0029$ and $q_{\rm in}=-24.006\pm0.045$. These results show that the background observations provide tight constraints on the initial density parameters and the late-time expansion history. The preferred value of $w_0$ is greater than $-1$, consistent with the thawing behaviour assumed in the model. The posterior also favours a small positive interaction parameter, although $\xi=0$ remains close to the 95\% credible region.

The next step is to obtain the background initial conditions required for the perturbation analysis. For this purpose, we propagate the background posterior from $a_{\rm in}=10^{-7}$ to $z_i=20$. More precisely, for each realization of the background parameters obtained from the MCMC analysis, we solve the radiation-inclusive background equations and evaluate the corresponding density parameters at $z_i=20$. We then calculate $b_i=\log_{10}\Omega_{\sb}(z_i)$ and $q_i=\log_{10}\Omega_{\sq}(z_i)$. The remaining parameters $w_0$, $\xi$ and $H_0$ are carried over from the same realization. In this way, the original background posterior is transformed into a posterior for the five parameters $\{b_i,q_i,w_0,\xi,H_0\}$ at $z_i=20$ (including $M_B$ which we are not explicitely showing). The parameter correlations are retained in this transformation. Thus, the constraints at $z_i=20$ are obtained from the original background analysis and do not require an independent fit to the background observations.

\begin{figure}[H]
\centering
\includegraphics[width=0.8\linewidth]{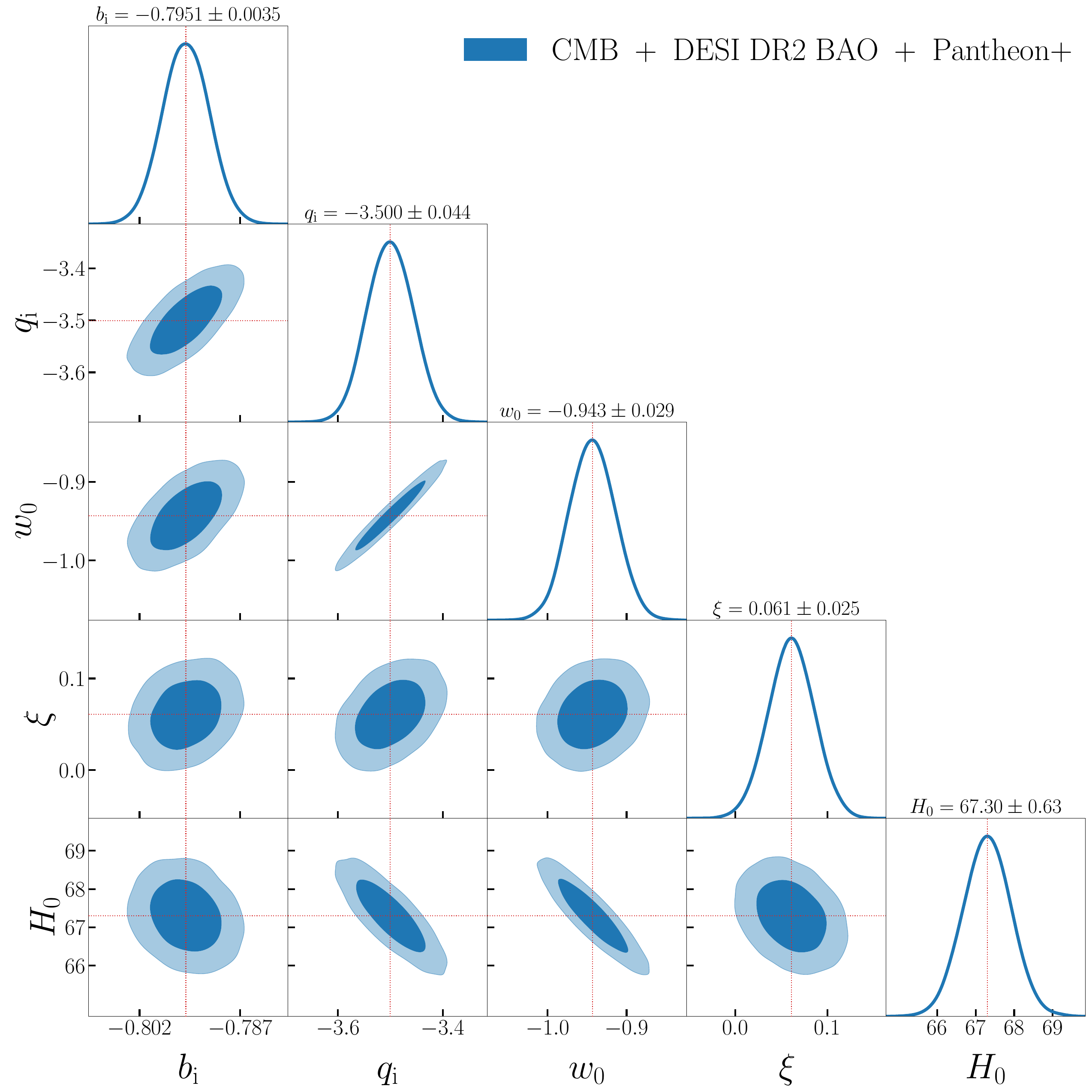}
\caption{Triangle plot for the model parameters constrained by CMB + DESI DR2 BAO + Pantheon+ (propagated to $z_i=20$).}
\label{fig:triangle_background}
\end{figure}

\autoref{fig:triangle_background} shows the marginalized posterior distributions and the 68\% and 95\% credible regions for these five parameters, propagated to $z_i=20$. We obtain $b_i=-0.7951\pm0.0035$, $q_i=-3.500\pm0.044$ and
\begin{align}
 H_0=67.30\pm0.63\,{\rm km\,s^{-1} \,Mpc^{-1}}\,, \quad
 w_0=-0.943\pm0.029\,, \quad \xi=0.061\pm0.025 \,.   
\end{align}
The parameters $b_i$ and $q_i$ describe the baryon and quintessence density fractions at $z_i=20$, respectively. The constraints on $w_0$, $\xi$ and $H_0$ remain consistent with those obtained from the original background analysis, as expected from the propagation procedure. The resulting posterior provides the background initial conditions for the subsequent perturbation analysis. From this point onwards, we neglect radiation in the evolution equations for $z\leq20$.

We also find that the interacting model provides a background fit comparable to that of the $w_0w_a$CDM model and a better best-fit $\chi^2$ than $\Lambda$CDM for the background only data considered here. This indicates that the interacting model can describe the background expansion observations as well as the commonly used phenomenological dynamical dark-energy parametrization. However, the best-fit $\chi^2$ alone is not sufficient to establish a statistical preference between models. We therefore do not attempt a formal model comparison in the present analysis.

We now include the growth rate measurements described in \autoref{sec:data}. For each set of background parameters at $z_i=20$, we solve the perturbation equations and calculate the total matter density contrast $\delta_{\sm}$ and the corresponding growth factor $D$. The observable $(f\sigma_8)(z)$ is then calculated using \autoref{eq:fsigma8ofz}. The perturbation analysis introduces one additional parameter, $\sigma_{8,0}$, which determines the present-day amplitude of matter fluctuations. The full parameter space is therefore $\{b_i, q_i,w_0,\xi,H_0,\sigma_{8,0}\}$. We use the five-dimensional background posterior obtained above as the prior information and include the SDSS and DESI growth measurements separately.

\begin{figure}[H]
\centering
\includegraphics[width=0.49\linewidth]{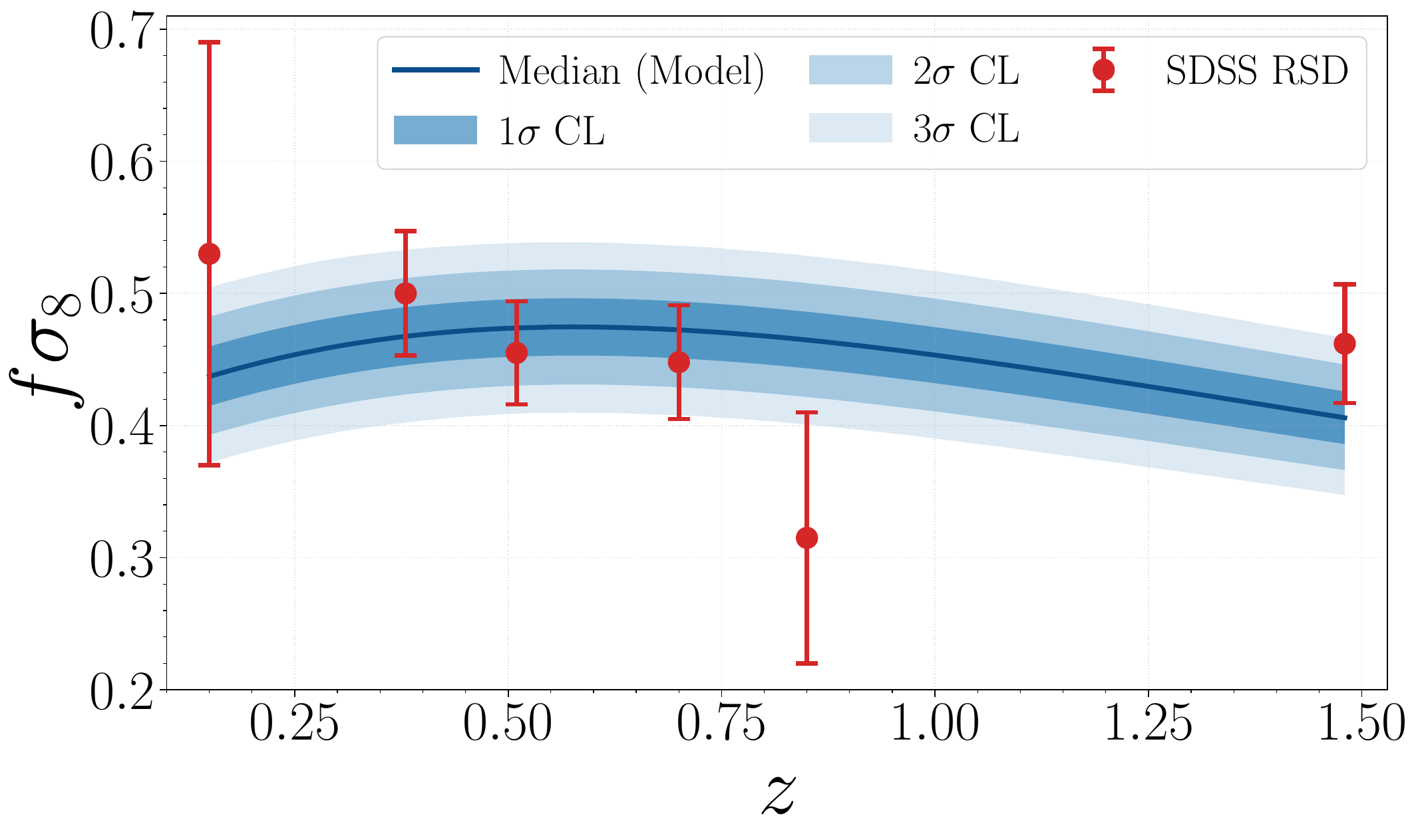}  
\includegraphics[width=0.49\linewidth]{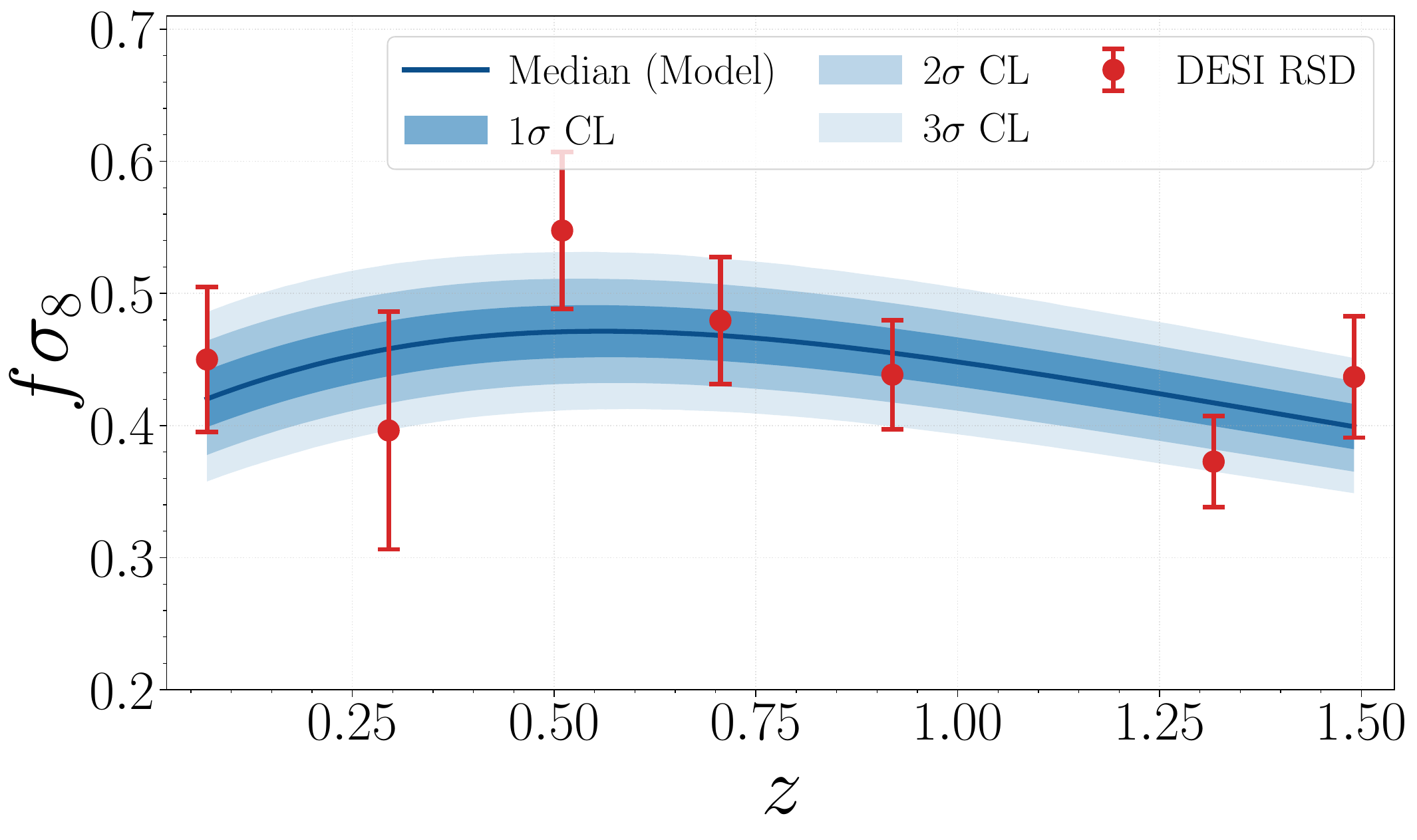}
\caption{Redshift evolution of the growth rate observable $(f\sigma_8)(z)$ reconstructed from the interacting model. The solid dark-blue lines denote the posterior median, while the shaded blue regions are the $1\sigma$, $2\sigma$, and $3\sigma$ credible intervals. Data points with error bars correspond to the SDSS  (\emph{left}) and DESI  (\emph{right}) RSD measurements.} \label{fig:fsigmadatapoints}
\end{figure}

\begin{figure}[H]
\centering
\includegraphics[width=0.8\linewidth]{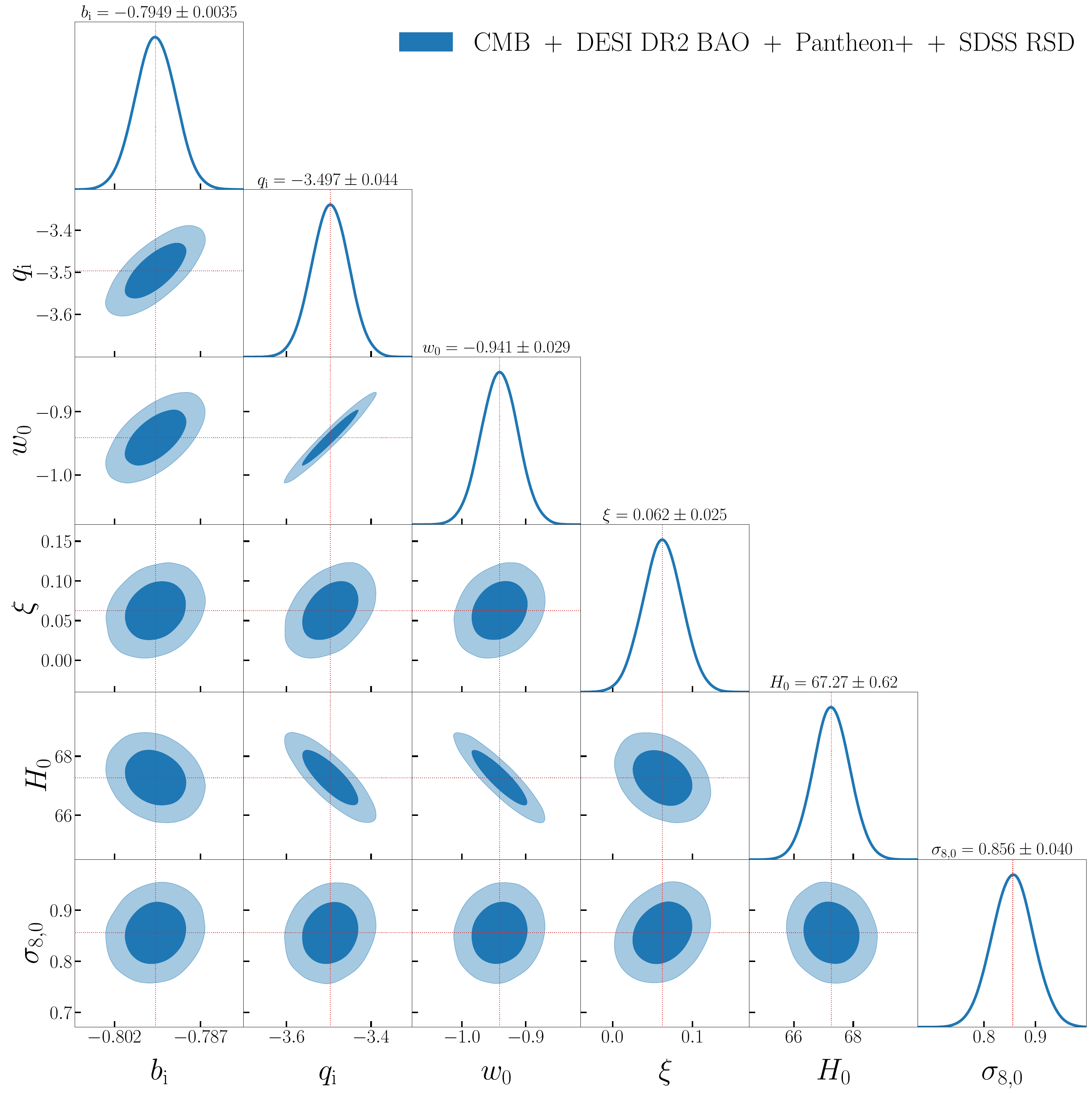}
\caption{Triangle plot showing the marginalized posterior distributions and the 68\% and 95\% credible regions for the model parameters constrained by CMB + DESI DR2 BAO + Pantheon+ + SDSS RSD.}
\label{fig:triangle_sdss}
\end{figure}

We first consider the six SDSS $f\sigma_8$ measurements described in \autoref{sec:data}. \autoref{fig:triangle_sdss} shows the marginalized posterior distributions and the 68\% and 95\% credible regions for the six parameters. We obtain $b_i=-0.7949\pm0.0035$, $q_i=-3.497\pm0.044$ and 
\begin{align}
 H_0 &=67.27\pm0.62\,{\rm km\,s^{-1}\,Mpc^{-1}}\,, \quad 
  w_0=-0.941\pm0.029\,, \quad \xi=0.062\pm0.025\,, 
  \notag \\
 \sigma_{8,0} &=0.856\pm0.040 \,.
\end{align} 
Comparing these results with \autoref{fig:triangle_background}, we find that the inclusion of SDSS growth measurements is consistent with the background results and does not significantly change the constraints on the background parameters. The posterior means remain close to their background-only values, and the uncertainties show only small changes. In particular, the uncertainty in the interaction parameter decreases only slightly. The main additional constraint is therefore on the present-day matter fluctuation amplitude $\sigma_{8,0}$.

\begin{figure}[H]
\centering
\includegraphics[width=0.8\linewidth]{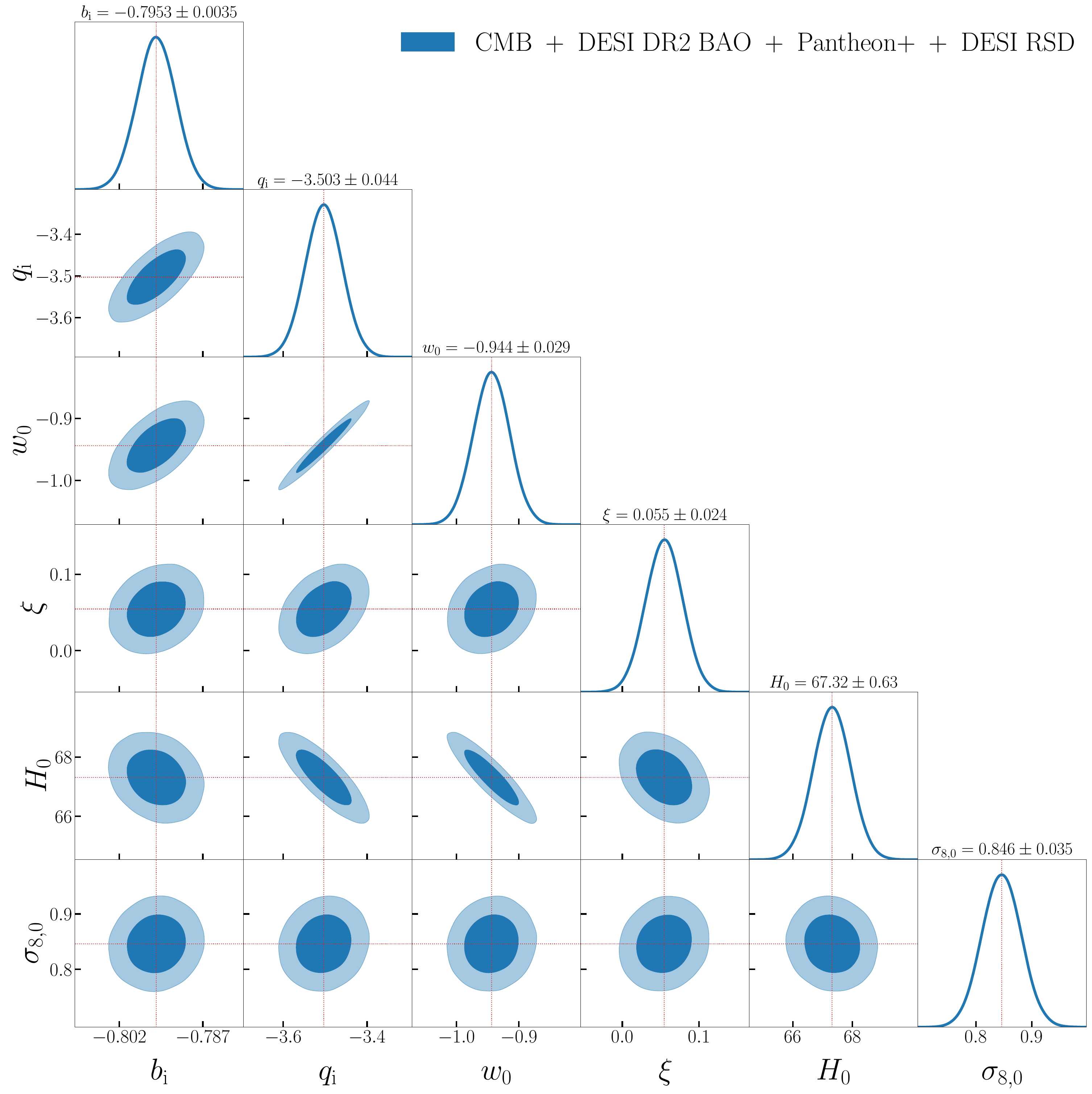}
\caption{As in \autoref{fig:triangle_sdss} but for DESI  RSD.}
\label{fig:triangle_desi}
\end{figure}

We next consider the seven DESI growth measurements described in \autoref{sec:data}. The corresponding posterior distributions are shown in \autoref{fig:triangle_desi}. We obtain $b_i=-0.7953\pm0.0035$, $q_i=-3.503\pm0.044$ and 
\begin{align}
   H_0 &=67.32\pm0.63\,{\rm km\,s^{-1}\, Mpc^{-1}} \, , \quad w_0=-0.944\pm0.029 \,, \quad \xi=0.055\pm0.024 \, ,
   \notag \\
   \sigma_{8,0} &=0.846\pm0.035 \, .
\end{align}
As in the SDSS analysis, the addition of the DESI growth measurements is consistent with the background results and does not significantly improve the background parameter constraints. For example, the uncertainty in $\xi$ decreases from approximately $0.025$ for the background-only analysis to $0.024$ after including DESI growth measurements. The constraints on $w_0$ and $H_0$ also remain almost unchanged.

The results from SDSS and DESI are consistent with each other. In particular, the present-day matter fluctuation amplitude is constrained to $\sigma_{8,0}=0.856\pm0.040$ from SDSS and $\sigma_{8,0}=0.846\pm0.035$ from DESI. The DESI result has an uncertainty approximately 12\% smaller than that obtained from SDSS. However, the improvement in the background parameter constraints is very small in both cases. Consequently, the present growth measurements provide limited additional information on the interaction parameter beyond that already obtained from the background observations. However it is important that the growth measurements are consistent with the background measurements.

These results should be interpreted in the context of the approximations used in the present analysis. For the growth measurements, we have adopted diagonal Gaussian likelihoods, neglecting the covariances among the RSD measurements and their possible correlations with the BAO observables. In particular, the DESI growth measurements and DESI BAO measurements are not necessarily statistically independent, since they can be derived from overlapping galaxy samples. Furthermore, the CMB information has been included through distance priors rather than the full CMB likelihood. A more complete analysis should include the available covariance matrices for the growth and BAO measurements, together with the full CMB temperature, polarization and lensing data. This would allow us to test whether the present constraints remain stable when these correlations and additional observables are included. It would also provide a more consistent basis for a formal model comparison between the interacting model, $\Lambda$CDM and $w_0w_a$CDM, using both goodness-of-fit statistics and model-selection criteria. We leave this analysis for future work.


\section{Conclusions} 
\label{sec:conclusion}

We have investigated a self-consistent  interacting dark sector model consisting of cold dark matter and quintessence dark energy. The interaction is specified through a covariant energy-momentum transfer four-vector aligned with the cold dark matter four-velocity. Consequently, there is energy transfer but no momentum transfer in the CDM rest frame -- and therefore there is no violation of the Equivalence Principle in CDM. The interaction depends on the local expansion rate and the energy densities of the dark sector components, becoming negligible at early times and more important at late times. We have derived the background and linear perturbation equations and obtained the evolution equations for matter density perturbations in the subhorizon approximation.

Using CMB distance priors, DESI DR2 BAO and Pantheon+ observations, we obtain 
\begin{align}
  w_0=-0.943\pm0.029 \quad \text{and} \quad  \xi=0.061\pm0.025 \, .
\end{align}
The interacting model provides a background fit comparable to $w_0w_a$CDM and a better best-fit $\chi^2$ than $\Lambda$CDM. Including SDSS and DESI RSD measurements, we obtain 
\begin{align}
\sigma_{8,0}&= 0.856\pm0.040~~ \text{(SDSS)} \, ,
\\
\sigma_{8,0}&=0.846\pm0.035 ~ \text{(DESI)} \, ,
\end{align}
However, these growth measurements do not significantly improve the constraints on the background parameters, including the interaction parameter $\xi$.

A more complete analysis should include the full CMB likelihood and the relevant covariances among RSD measurements and between RSD and BAO observations. This will allow a more robust constraint on the interaction and a proper statistical model comparison with $\Lambda$CDM and $w_0w_a$CDM.

\acknowledgments
BRD is supported by the South African Radio Astronomy Observatory and the National Research Foundation.

\appendix

\section{Background evolution including radiation}
\label{app:radiation_background}

We extend the autonomous system of \autoref{sec:autonomous_system} to include radiation, which is necessary for computing the CMB distance prior and the sound horizon. The radiation density parameter is $\Omega_{\sr}=
{8\pi G\bar\rho_{\sr}}/{(3H^2)}$ and the
Friedmann constraint is
$\Omega_{\sc}= 1-\Omega_{\sr} -\Omega_{\sb}-\Omega_{\sq}$.
Thus $\Omega_{\sr}$, $\Omega_{\sb}$, and
$\Omega_{\sq}$ are the three independent density parameters and the autonomous
system is
\begin{align}
\Omega_{\sr}' &= \Omega_{\sr} \left(3w_{\sq}\Omega_{\sq} + \Omega_{\sr} - 1\right) \, ,
\\
\Omega_{\sb}' &= \Omega_{\sb} \left(3w_{\sq} \Omega_{\sq} + \Omega_{\sr}\right) \, ,
\\
\Omega_{\sq}' &= 3w_{\sq} \Omega_{\sq} (\Omega_{\sq} - 1)
+\Omega_{\sq}\Omega_{\sr} - 3\xi \frac{
(1 - \Omega_{\sr} - \Omega_{\sb} - \Omega_{\sq})
\Omega_{\sq}^{2}}{(1-\Omega_{\sr}-\Omega_{\sb})^{2}} \, ,
\\
w_{\sq}' &= \frac{(1+w_{\sq})(1+2w_0-w_{\sq})}{2(1+w_0)} \, .
\end{align}
The initial conditions are specified at $a_{\rm in}=10^{-7}$, corresponding to $N_{\rm in}\approx-16.12$ and
\begin{equation}
w_{{\sq},\rm in} = -1+\frac{2(1+w_0)a_{\rm in}}{1+a_{\rm in}} \, .
\end{equation}

\begin{figure}[H]
\centering
\includegraphics[width=0.8\linewidth]{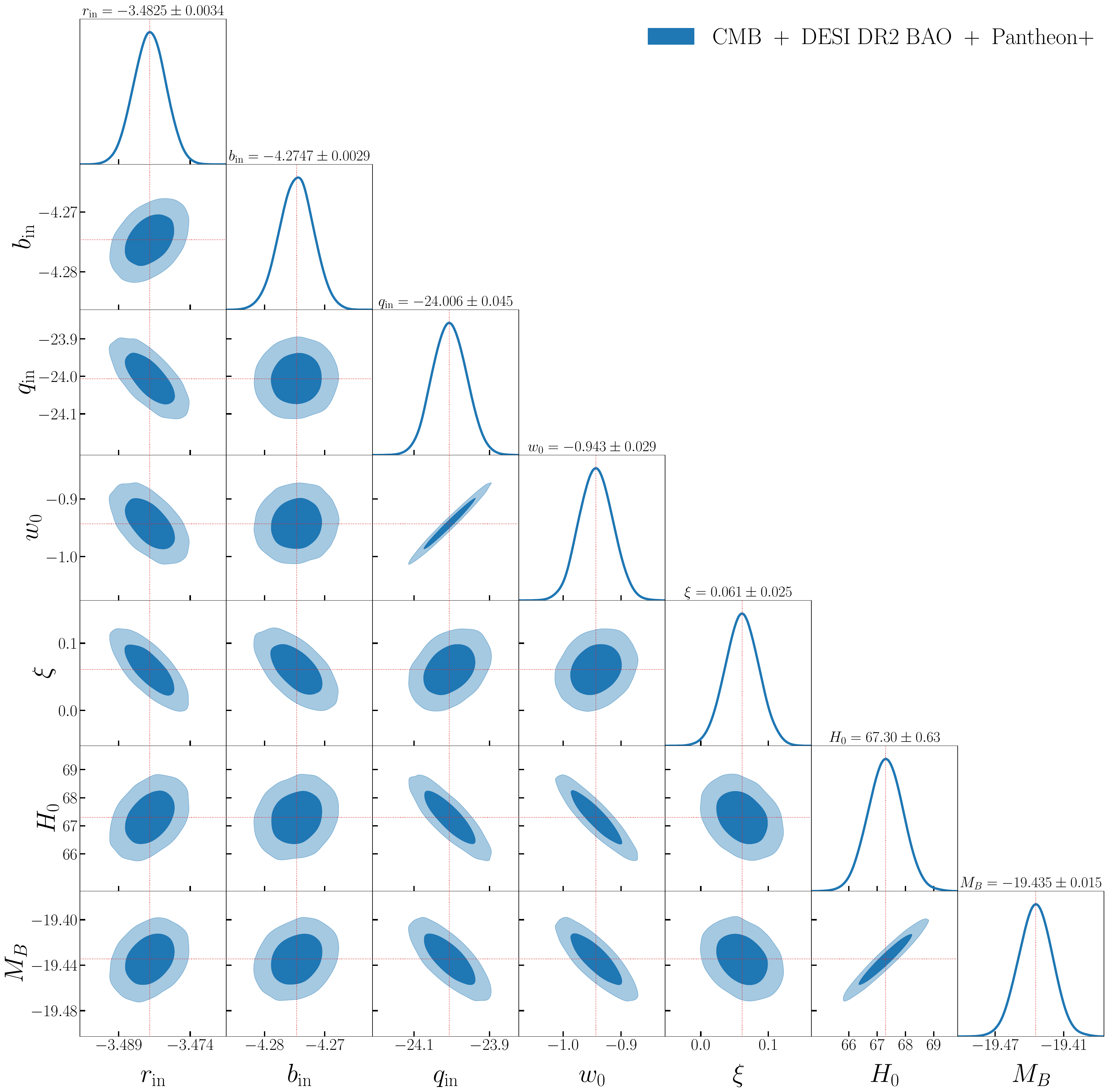} 
\caption{Background only: Triangle plot for CMB + DESI DR2 BAO + Pantheon+ constraints.
\label{fig:triangle_background_full}}
\end{figure}

The marginalized posterior distributions for the full seven-dimensional background parameter space are shown in \autoref{fig:triangle_background_full}. The constraints are obtained using the CMB distance prior, DESI DR2 BAO and Pantheon+ observations, with the background evolution initialized at $a_{\rm in}=10^{-7}$ and radiation included throughout. The posterior distributions constrain the initial density parameters to $r_{\rm in}=-3.4825\pm0.0034$, $b_{\rm in}=-4.2747\pm0.0029$ and $q_{\rm in}=-24.006\pm0.045$. The remaining parameters are constrained to $w_0=-0.943\pm0.029$, $\xi=0.061\pm0.025$ and $H_0=67.30\pm0.63\,{\rm km\,s^{-1}\,Mpc^{-1}}$, while the supernova absolute magnitude is $M_B=-19.435\pm0.015$. These posterior samples are subsequently propagated to $z_i=20$ to obtain the initial conditions for the late-time background and perturbation analysis for $z<20$. 

\clearpage

\bibliographystyle{JHEP}
\bibliography{reference_library}

\end{document}